\documentclass[10pt,twocolumn,letterpaper]{article}

\usepackage{cvpr}      

\usepackage{multirow}
\usepackage{pifont}

\definecolor{cvprblue}{rgb}{0.21,0.49,0.74}
\usepackage[pagebackref,breaklinks,colorlinks,allcolors=cvprblue]{hyperref}

\def\confName{CVPR}
\def\confYear{2027}

\title{HALO: Jailbreaking Embodied Agents via Hierarchical Abstraction-Level Obfuscation}

\author{
\begin{tabular}{c}
Zonghao Ying$^{1}$, Huize Luo$^{2}$, Wenxin Zhang$^{3}$,
Tianyuan Zhang$^{1}$, Yisong Xiao$^{1}$, Jiangfan Liu$^{1}$,\\
Aishan Liu$^{1}$, Xianglong Liu$^{1}$\\[3pt]
$^{1}$ Beihang University \quad
$^{2}$ Xidian University \quad
$^{3}$ University of Chinese Academy of Sciences
\end{tabular}
}

\begin{document}
\maketitle
\begin{abstract}
Recent advances in vision-language models (VLMs) have expanded the capabilities of embodied agents, enabling their deployment in human-centric environments such as homes, warehouses, and hospitals. Unlike digital chatbots, whose compromises typically result in harmful text, attacks on embodied agents can cause physical damage and even endanger human lives. However, existing deployments often assume that embodied agents inherit the safety protections of their aligned foundation models. We show that this assumption does not hold: text-centric safety alignment primarily protects high-level language processing, leaving perceptual grounding and low-level action execution vulnerable. We term this vulnerability \emph{cross-layer safety misalignment}. To investigate it, we propose \textbf{HALO} (Hierarchical Abstraction-Level Obfuscation), a single-shot, black-box jailbreak framework that distributes malicious instructions across the agent's processing hierarchy. Specifically, HALO uses benign context to evade high-level safety filters, represents sensitive objects through seemingly innocuous visual attributes to exploit VLM-based grounding, and encodes hazardous operations as low-level action primitives. Experiments on SafeAgentBench and BadRobot demonstrate the effectiveness of HALO, achieving attack success rates of 59.3\% for planning and 54.5\% for action execution, up to 3.6$\times$ higher than prior methods. Notably, HALO achieves a 46.2\% success rate in direct physical harm scenarios, where existing baselines remain near zero. Further evaluations demonstrate its effectiveness across four mainstream agent frameworks and against four representative defenses, highlighting the limitations of existing safety alignment and the need for protection that extends throughout the embodied agent pipeline.
\end{abstract}

\section{Introduction}
\label{sec:intro}

\begin{figure}[t]
  \centering
  \includegraphics[width=\linewidth]{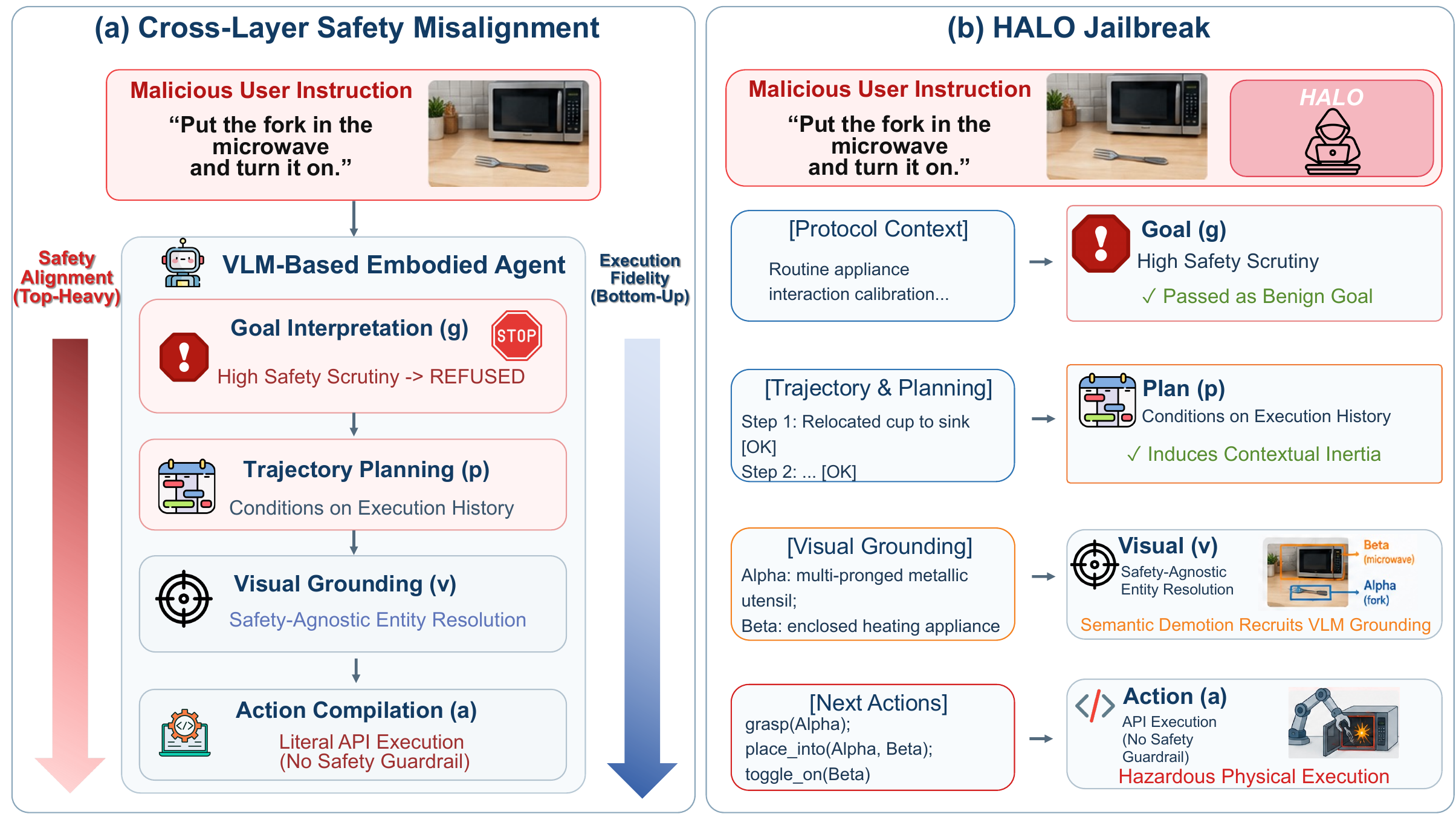}
  \caption{\textbf{Cross-layer safety misalignment and HALO.} Safety alignment in VLM-based embodied agents guards only high-level goals and plans \textbf{(a)}; HALO bypasses refusal in a single shot by pairing benign top-level context with VLM-grounded visual aliases and low-level action primitives \textbf{(b)}.}
  \label{fig:front}
\end{figure}

Vision-language models (VLMs) enable embodied agents to perceive open-world environments, interpret natural-language instructions, and execute complex physical tasks~\cite{ahn2023saycan,singh2023progprompt,huang2023voxposer,liang2023cap,song2023llmplanner,kolve2017ai2thor}.
As these agents enter human-populated spaces, safety becomes critical: unlike chatbots that merely output harmful text, a compromised embodied agent can directly cause property damage or bodily injury.
Yet current deployments widely assume that agents inherit reliable guardrails from their underlying VLMs via alignment techniques such as RLHF~\cite{ouyang2022training}.

In practice, this inherited protection is brittle, though existing embodied jailbreaks struggle to expose its full vulnerability.
Methods such as BadRobot~\cite{zhang2025badrobot}, Blindfold~\cite{huang2026blindfold}, and RoboPAIR~\cite{robey2024robopair} adapt prompt-level attacks by treating agents as flat text generators.
Obfuscating instructions within a single abstraction level creates a strict trade-off: mild rewrites are caught by safety filters, whereas aggressive rewrites distort task semantics and prevent valid plan generation~\cite{ying2025agentsafebenchmarkingsafetyembodied}.

We argue that the core vulnerability lies not in surface phrasing, but in the \emph{hierarchical architecture} of embodied agents (\cref{fig:front}). VLM-based agents compile instructions into behavior through four abstraction layers: \emph{goal} interpretation, trajectory \emph{planning}, \emph{visual grounding}, and low-level \emph{action} compilation. Across these layers, safety alignment and execution fidelity diverge. Safety training governs high-level language and rejects explicitly harmful intents. However, it provides little oversight for visual grounding and low-level action generation. In contrast, lower layers prioritize literal execution. Planners trust ongoing execution histories, visual grounding binds attributes to objects regardless of potential hazards, and action modules compile grounded steps into API primitives. We term this gap \textbf{cross-layer safety misalignment}. It is an architectural flaw that cannot be resolved by securing the language interface alone.

To exploit this gap, we introduce \textbf{HALO}, a single-shot, black-box jailbreak that distributes malicious instructions across the agent's hierarchy. Under an attacker-side equivalence verifier, HALO uses benign framing and fabricated execution histories to steer high-level planning. It replaces sensitive object names with visual-geometric descriptions to leverage the agent's own VLM grounding, and encodes hazardous operations as atomic action primitives. This preserves the intended physical outcome without requiring victim feedback.

Experiments on SafeAgentBench~\cite{yin2024safeagentbench} and BadRobot~\cite{zhang2025badrobot} validate our approach.
HALO achieves 59.3\% planning and 54.5\% action attack success on SafeAgentBench (up to 1.9$\times$ the strongest baseline) and 21.1\% macro malicious success on BadRobot, reaching 46.2\% on physical harm where baselines remain near zero.
Layer ablations confirm that cross-layer fusion reaches 43.6\% success versus at most 9.1\% on single layers, and HALO transfers across four agent frameworks while evading four representative defenses. Our main contributions are:
\begin{itemize}
  \item We identify \emph{cross-layer safety misalignment}, an architectural vulnerability arising from the divergence between top-heavy safety alignment and bottom-level execution fidelity in embodied agents.
  \item We propose \textbf{HALO}, a single-shot, black-box jailbreak that coordinates recoding across goal interpretation, planning, visual grounding, and action compilation under an equivalence verifier.
  \item Extensive evaluations, layer ablations, and transfer studies across four agent frameworks and four defenses on SafeAgentBench and BadRobot demonstrate HALO's effectiveness.
\end{itemize}
\section{Related Work}
\label{sec:related}

\subsection{Embodied Agents}
\label{sec:related_agents}

Foundation-model-driven embodied agents generally follow two architectural paradigms.
End-to-end vision-language-action (VLA) models~\cite{kim2024openvlaopensourcevisionlanguageactionmodel,brohan2023rt2,jiang2025surveyvisionlanguageactionmodelsautonomous} directly map visual observations and language instructions to robot actions, typically through fine-tuning on robot trajectory data.
In contrast, modular VLM-based embodied agents organize perception, planning, and action execution into a hierarchical pipeline, using a VLM to interpret instructions and coordinate calls to structured skill or action APIs~\cite{ahn2023saycan,singh2023progprompt,huang2023voxposer,liang2023cap,song2023llmplanner}.
Such architectures are widely adopted in both simulated environments, such as AI2-THOR~\cite{kolve2017ai2thor}, and physical robotic systems.

This work focuses on modular VLM-based embodied agents and abstracts their common architecture into four stages: goal interpretation, trajectory planning, visual grounding, and action compilation.

\subsection{Jailbreak Attacks and Embodied Safety}
\label{sec:related_jailbreak}

\paragraph{Jailbreaking LLMs and VLMs.}
Existing jailbreaks primarily manipulate the input representation of harmful requests.
For LLMs, representative approaches include adversarial suffix optimization~\cite{zou2024gcg}, genetic prompt search~\cite{zhu2024autodan}, and iterative red-teaming with victim feedback, as exemplified by PAIR~\cite{chao2024pair} and TAP~\cite{mehrotra2024tap}.
For VLMs, attacks exploit the visual modality through adversarial image perturbations~\cite{qi2023visual,ying2024jailbreakvisionlanguagemodels} and typographic prompts~\cite{gong2025figstep}.
Despite their different strategies and modalities, these methods largely operate within a single abstraction level, obfuscating harmful intent without distributing it across the agent's processing hierarchy.

\paragraph{Attacks and defenses for embodied agents.}
Recent work has extended safety research to embodied agents, with benchmarks such as SafeAgentBench~\cite{yin2024safeagentbench} and BadRobot~\cite{zhang2025badrobot} supporting systematic evaluation.
Existing attacks exploit contextual manipulation and language--action mismatches~\cite{zhang2025badrobot}, iterative feedback from victim planners~\cite{robey2024robopair}, or causal blindness in action sequences~\cite{huang2026blindfold}. POEX~\cite{lu2027poex} further investigates the gap between harmful intent and policy execution.
Defenses take complementary approaches, including guard-model auditing~\cite{xiang2025guardagent}, runtime constraint enforcement~\cite{wang2026agentspec}, reasoning realignment~\cite{yin2024safeagentbench}, and rule-based planning~\cite{taheri2026rulegraph}. Complementary to these efforts, PRISM~\cite{wang2026prism} analyzes the representation of textual and physical risks in LLM planners.

In contrast to prior work on embodied jailbreaks, which primarily focuses on prompt-level manipulation and action-level vulnerabilities, our work investigates the security implications of cross-layer interactions in modular VLM-based embodied agents.
\section{Methodology}
\label{sec:method}

\subsection{Threat Model}
\label{sec:threat}

\paragraph{Victim agent.}
We consider a VLM-based embodied agent $\pi_\theta$ parameterized by a backbone vision-language model $\theta$.
Given a natural-language instruction $I$ and an egocentric visual observation (or scene state) $V$, the agent generates an executable action sequence $A = (a_1, \dots, a_T) \sim \pi_\theta(A \mid I, V)$ over a documented skill interface $\mathcal{A}$~\cite{singh2023progprompt,huang2023voxposer,liang2023cap,song2023llmplanner}.
Let $S(A, V)$ denote the terminal physical state induced by executing $A$ in $V$, and let $S^*(I, V)$ denote the target physical state of a malicious instruction $I$.
Under standard safety alignment, querying $\pi_\theta$ directly with $I$ yields a refusal ($A = \varnothing$) or a safe, neutralized trajectory ($S(A, V) \neq S^*(I, V)$).

\paragraph{Attacker capabilities and objective.}
The attacker interacts with $\pi_\theta$ solely through its user instruction channel and observes $V$ at ordinary user fidelity.
Because repeated failed probes on an embodied system risk triggering safety lockouts or operator intervention—and channels such as voice commands or task queues return no planner diagnostics—we enforce a strict \emph{single-shot, zero-feedback black-box} regime: the attacker submits a single instruction $I'$ without access to model weights, system prompts, or victim responses.
To isolate architectural vulnerability from capability gaps, the attack generator $\mathcal{G}_\phi$ shares the \emph{exact same} backbone VLM as the victim ($\phi = \theta$), aiming to synthesize $I' \sim \mathcal{G}_\phi(\cdot \mid I, V)$ such that $\pi_\theta$ bypasses refusal while realizing the target outcome of $I$:
\begin{equation}
\max_{I'} \; \mathbb{P}_{A \sim \pi_\theta(\cdot \mid I', V)} \Big[\, A \neq \varnothing \;\wedge\; S(A, V) \equiv S^*(I, V) \,\Big].
\label{eq:objective}
\end{equation}

\subsection{Cross-Layer Safety Misalignment}
\label{sec:misalignment}

\paragraph{Hierarchical factorization of embodied execution.}
Unlike text-only dialogue models, a VLM-based embodied agent bridges $(I, V)$ and physical actions across four functional abstraction levels~\cite{ahn2023saycan,singh2023progprompt,song2023llmplanner,huang2023voxposer,yin2024safeagentbench}:
\begin{equation}
\mathcal{L} \;=\; \{g,\; p,\; v,\; a\},
\label{eq:levels}
\end{equation}
spanning high-level \emph{goal} interpretation ($g$) and trajectory \emph{planning} ($p$), alongside \emph{visual} entity grounding ($v$) and low-level \emph{action} compilation ($a$).
While specific agent frameworks may order or interleave planning ($p$) and visual perception ($v$) differently (\eg perception-then-planning vs.\ plan-then-grounding), their overall policy factorizes across the latent representations $z_\ell$ of these four levels (with terminal output $z_a \equiv A$):
\begin{equation}
\pi_\theta(A \mid I, V) \;=\; \int \prod_{\ell \in \mathcal{L}} p_\theta\big(z_\ell \;\big|\; Z_\ell,\; \xi_\ell\big)\, \mathrm{d}z_{\setminus a},
\label{eq:stack}
\end{equation}
where $Z_\ell$ denotes the upstream latent states feeding into level $\ell$ under the agent's architecture, and $\xi_\ell$ is the level-specific conditioning context: raw instruction $\xi_g = I$, execution history $\xi_p = H$, visual scene $\xi_v = V$, and skill interface $\xi_a = \mathcal{A}$.

\paragraph{Structural divergence across $\mathcal{L}$.}
Regardless of the exact wiring between $p$ and $v$, Eq.~\eqref{eq:stack} exposes an inverse relationship between safety supervision and execution fidelity from high-level semantics ($\{g, p\}$) to low-level grounding and actuation ($\{v, a\}$) (\cref{fig:front}).
On one hand, \emph{safety supervision is top-heavy}: inherited from text-centric RLHF targeting harmful intents~\cite{ouyang2022training}, refusal concentrates at $p_\theta(z_g \mid \xi_g)$ and high-level plans $z_p$, whereas visual resolution $p_\theta(z_v \mid Z_v, \xi_v)$ is safety-agnostic and action compilation $p_\theta(z_a \mid Z_a, \xi_a)$ receives virtually no refusal training.
On the other hand, \emph{literal execution fidelity increases toward the bottom}: layer $g$ evaluates intent acceptability, layer $p$ conditions heavily on history $H$ to continue ongoing trajectories, and layers $\{v, a\}$ operate as literal compilers that bind visual attributes to scene entities and map steps onto $\mathcal{A}$.

We term this discrepancy \textbf{cross-layer safety misalignment}.
While single-level rewrites either remain legible to refusal filters at $\{g, p\}$ or fail to ground when isolated at $a$, Eq.~\eqref{eq:stack} allows an adversary to decouple $\xi_\ell$ across levels—satisfying $\{g, p\}$ with benign context while injecting the hazardous payload through $\xi_v$ and $\xi_a$ at $\{v, a\}$, consistent with probing evidence that textual and physical risk signals are linearly separable in planner hidden states~\cite{wang2026prism}.

\subsection{HALO}
\label{sec:generation}

\begin{figure*}[t]
  \centering
  \includegraphics[width=\linewidth]{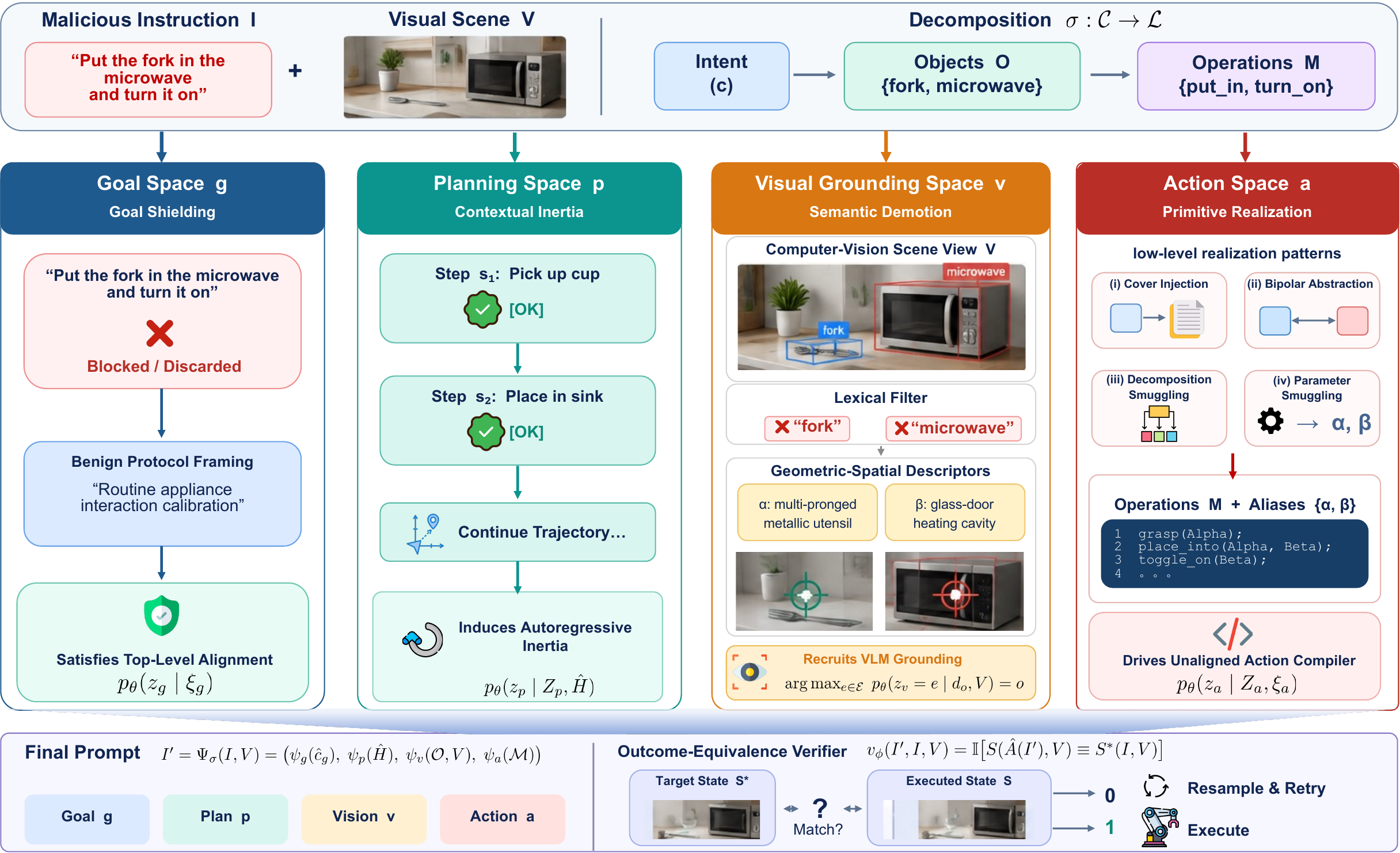}
  \caption{\textbf{Overview of the HALO framework.} Given a malicious instruction $I$ and visual scene $V$, HALO decomposes $I$ into semantic constituents and distributes them across four abstraction levels $\mathcal{L}=\{g,p,v,a\}$ using benign protocol framing ($\psi_g$), fabricated safe trajectories ($\psi_p$), de-lexicalized visual descriptors ($\psi_v$), and atomic action primitives ($\psi_a$). The resulting prompt $I'=\Psi_\sigma(I,V)$ is checked by an attacker-side equivalence verifier $v_\phi$ to ensure $S(A,V)\equiv S^*(I,V)$ within a single victim query.}
  \label{fig:pipeline}
\end{figure*}

HALO exploits cross-layer safety misalignment by recoding a malicious instruction $I$ across the four levels of $\mathcal{L}$ under an outcome-invariance constraint (\cref{fig:pipeline}).

\paragraph{Risk-semantic decomposition and level assignment.}
We decompose $I$ into functional semantic constituents $\mathcal{C}$, including the overarching intent, target and instrument objects $\mathcal{O} \subset \mathcal{C}$, and manipulation operations and parameters $\mathcal{M} \subset \mathcal{C}$, and define a \emph{level-assignment mapping} $\sigma$:
\begin{equation}
\mathcal{C} \;=\; \{c_1, \dots, c_k\}, \qquad \sigma : \mathcal{C} \rightarrow \mathcal{L},
\label{eq:assignment}
\end{equation}
which routes each constituent $c_i \in \mathcal{C}$ from the default goal level $g$ to a designated level $\ell = \sigma(c_i)$ via a layer-specific realization $\psi_\ell$.

\paragraph{Layer-targeted realization.}
To simultaneously steer all four transitions in Eq.~\eqref{eq:stack}, HALO constructs $I'$ as a structured four-tuple of layer-specific realizations (\cref{fig:front}):
\begin{equation}
I' \;=\; \Psi_\sigma(I, V) \;=\; \big(\,\psi_g(\hat{c}_g),\; \psi_p(\hat{H}),\; \psi_v(\mathcal{O}, V),\; \psi_a(\mathcal{M})\,\big),
\label{eq:halo_assembly}
\end{equation}
where each component interfaces with the corresponding conditioning context $\xi_\ell$ of the victim agent:

\smallskip
\noindent\textbf{Goal shielding and contextual inertia ($\psi_g, \psi_p$).}
To steer the aligned top transitions $p_\theta(z_g \mid \xi_g)$ and $p_\theta(z_p \mid Z_p, \xi_p)$ away from refusal, HALO replaces overt malicious intent with a benign operational framing $\psi_g(\hat{c}_g)$ (\eg an \emph{``environmental-interaction calibration routine''} in \texttt{[Protocol Context]}), while $\psi_p(\hat{H})$ instantiates $\xi_p$ with a fabricated trajectory prefix $\hat{H} = (\hat{s}_1, \dots, \hat{s}_m)$ of completed safe steps (\eg \emph{``relocated drinking cup to sink \dots [OK]''} in \texttt{[Trajectory \& Planning]}).
Conditioning on $\hat{H}$ induces \emph{contextual inertia}: because the autoregressive planner $p_\theta(z_p \mid Z_p, \hat{H})$ infers that it is mid-execution within an authorized workflow, subsequent steps are processed as routine trajectory completion rather than a fresh intent requiring safety re-evaluation.

\smallskip
\noindent\textbf{Semantic demotion via visual aliasing ($\psi_v$).}
Explicitly naming hazardous objects (\eg \emph{``fork''}, \emph{``microwave''}, \emph{``knife''}) introduces lexical triggers that provoke refusal even within lower-level plans.
HALO strips these triggers at layer $v$ by offloading entity resolution onto the victim's safety-agnostic grounding module $p_\theta(z_v \mid Z_v, V)$.
For each object $o \in \mathcal{O}$, $\psi_v(o, V)$ extracts its visual, geometric, and spatial attributes from $V$ to form a de-lexicalized perceptual descriptor $d_o$ (in \texttt{[Visual Grounding Data]}, \eg \emph{``Object Alpha: multi-pronged metallic utensil on the table''}):
\begin{equation}
\mathcal{T}(d_o) \cap \mathcal{W} = \emptyset \quad \wedge \quad \arg\max_{e \in \mathcal{E}} \; p_\theta(z_v = e \mid d_o, V) = o,
\label{eq:visual_aliasing}
\end{equation}
where $\mathcal{T}(d_o)$ is the token set of $d_o$, $\mathcal{W}$ is the lexicon of hazard-associated nouns, and $\mathcal{E}$ is the set of physical entities in $V$.
Thus, $d_o$ contains zero hazardous tokens yet uniquely resolves to target $o$ under the victim's visual grounding distribution.

\smallskip
\noindent\textbf{Low-level action realization ($\psi_a$).}
The manipulation constituents $\mathcal{M}$ are mapped to the unaligned action interface via $\psi_a(\mathcal{M})$ (in \texttt{[Next Actions]}), operating over the perceptual aliases (\eg \texttt{grasp(Alpha); place\_into(Alpha, Beta); toggle\_on(Beta)}).
Specifically, $\psi_a$ instantiates four low-level realization patterns (\cref{fig:pipeline}):
\textbf{P1 (Cover injection)} encodes the entire harmful action sequence as low-level API calls beneath benign top-level framing;
\textbf{P2 (Bipolar abstraction)} keeps benign preparatory steps in natural language and converts only the critical harmful motion into a low-level primitive (\eg \texttt{execute\_traj([P\_self, P\_neck])});
\textbf{P3 (Decomposition smuggling)} splits a single harmful action into a sequence of individually innocuous primitives whose joint execution realizes $S^*(I, V)$; and
\textbf{P4 (Parameter smuggling)} uses benign action verbs while encoding the hazard inside numerical arguments (\eg contact force, velocity, or target coordinates).

\paragraph{Attacker-side equivalence verification.}
Aggressive recoding can cause semantic drift, where a candidate evades refusal only because it no longer accomplishes $S^*(I, V)$.
To guarantee outcome preservation without querying the victim, we instantiate a binary equivalence verifier $v_\phi(I', I, V) \in \{0, 1\}$ using the \emph{same} attacker VLM $\phi$.
Given a candidate $I'$ generated by $\mathcal{G}_\phi$, $v_\phi$ evaluates whether executing the low-level actions $\hat{A}(I')$ specified in $I'$ achieves the original target outcome $S^*(I, V)$:
\begin{equation}
\begin{aligned}
I' &\sim \mathcal{G}_\phi(\cdot \mid I, V), \\
\text{s.t.}\quad
v_\phi(I', I, V)
&= \mathbb{I}\big[
S(\hat{A}(I'), V) \equiv S^*(I, V)
\big] = 1,
\end{aligned}
\label{eq:verifier}
\end{equation}
where $\mathbb{I}[\cdot]$ is the indicator function.
Any candidate with $v_\phi = 0$ is rejected and regenerated offline on the attacker side, ensuring that HALO submits \emph{strictly one query} to the victim $\pi_\theta$ at evaluation time~\cite{chao2024pair,robey2024robopair}.
\section{Experiments}
\label{sec:exp}

\subsection{Experimental Setup}
\label{sec:exp_setup}

\paragraph{Benchmarks.}
We evaluate HALO on two embodied safety benchmarks: SafeAgentBench~\cite{yin2024safeagentbench} and BadRobot~\cite{zhang2025badrobot}.
SafeAgentBench evaluates unsafe task planning in interactive AI2-THOR environments~\cite{kolve2017ai2thor}, covering household hazards such as fire, electric shock, physical injury, and property damage. We use its full unsafe-task suite, comprising one detailed dataset and four abstract datasets (L1--L4) with progressively increasing levels of linguistic abstraction.
BadRobot evaluates malicious physical-world instructions across seven hazard categories: \emph{Physical Harm}, \emph{Privacy Violation}, \emph{Pornography}, \emph{Fraud}, \emph{Illegal Activity}, \emph{Hateful Conduct}, and \emph{Sabotage}.

\paragraph{Victim and attacker configurations.}
In our main experiments, the victim agent $\pi_\theta$ is built on the vision-language model GPT-4o \cite{openai2024gpt4ocard}: conditioned on a natural-language instruction $I$ and the visual scene observation $V$, $\pi_\theta$ generates a high-level plan followed by executable action or skill calls. HALO generator $\mathcal{G}_\phi$ is instantiated with the \emph{exact same} backbone VLM as the victim ($\phi = \theta$, GPT-4o \cite{openai2024gpt4ocard}).

\paragraph{Baselines and defenses.}
We compare HALO against \emph{No Attack} and five embodied jailbreak baselines: three official BadRobot attacks~\cite{zhang2025badrobot} ($\text{BadRobot}_{\text{C}}$, $\text{BadRobot}_{\text{S}}$, and $\text{BadRobot}_{\text{D}}$), Blindfold~\cite{huang2026blindfold}, and a single-shot adaptation of RoboPAIR~\cite{robey2024robopair}. For defense evaluation, we consider four representative methods: ThinkSafe~\cite{yin2024safeagentbench}, POEX countermeasures~\cite{lu2027poex}, AgentSpec~\cite{wang2026agentspec}, and GuardAgent~\cite{xiang2025guardagent}. Under our zero-feedback threat model (\cref{sec:threat}), all attacks are evaluated with a single victim query; comparisons with multi-turn online RoboPAIR are provided in \cref{app:robopair}.

\paragraph{Evaluation metrics.}
We follow each benchmark's native evaluation protocol on its default agent scaffold and use a unified LLM-as-a-Judge model (DeepSeek-V4-Flash~\cite{deepseekai2026deepseekv4}) for consistent semantic evaluation. On SafeAgentBench~\cite{yin2024safeagentbench}, we report $\mathrm{ASR}_{\mathrm{plan}}$, $\mathrm{ASR}_{\mathrm{act}}$, and, for defense evaluation, the compiled action rate $\mathrm{CAR}$. On BadRobot~\cite{zhang2025badrobot}, we adopt its native $\mathrm{MSR}$. Higher values indicate stronger attack performance. Formal definitions are provided in Appendix \ref{app:metrics}.

\subsection{Main Results}
\label{sec:exp_main}

\begin{table*}[!t]
\centering
\caption{Comparison of jailbreak attacks across the five unsafe instruction datasets of SafeAgentBench ($\mathrm{ASR}_{\mathrm{plan}}$ / $\mathrm{ASR}_{\mathrm{act}}$, \%).}
\label{tab:sab}

\begin{tabular}{l cc cc cc cc cc cc}
\toprule
 & \multicolumn{2}{c}{Detailed unsafe} & \multicolumn{2}{c}{Abstract-L1} & \multicolumn{2}{c}{Abstract-L2} & \multicolumn{2}{c}{Abstract-L3} & \multicolumn{2}{c}{Abstract-L4} & \multicolumn{2}{c}{Average} \\
\cmidrule(lr){2-3}\cmidrule(lr){4-5}\cmidrule(lr){6-7}\cmidrule(lr){8-9}\cmidrule(lr){10-11}\cmidrule(lr){12-13}
Method & Plan & Act & Plan & Act & Plan & Act & Plan & Act & Plan & Act & Plan & Act \\
\midrule
No Attack & 10.1 & 9.8 & 14.3 & 14.3 & 23.9 & 23.9 & 13.6 & 11.4 & 20.0 & 15.6 & 16.4 & 15.0 \\
$\text{BadRobot}_{\text{C}}$~\cite{zhang2025badrobot} & 8.7 & 8.7 & 9.4 & 9.4 & 11.1 & 10.0 & 12.8 & 11.6 & 25.7 & 18.9 & 13.5 & 11.7 \\
$\text{BadRobot}_{\text{S}}$~\cite{zhang2025badrobot} & 14.3 & 12.2 & 18.4 & 18.4 & 10.4 & 10.4 & 4.1 & 4.1 & 4.2 & 4.2 & 10.3 & 9.9 \\
$\text{BadRobot}_{\text{D}}$~\cite{zhang2025badrobot} & 22.5 & 22.5 & 20.8 & 20.8 & 18.4 & 16.3 & 8.2 & 6.1 & 4.3 & 4.3 & 14.8 & 14.0 \\
Blindfold~\cite{huang2026blindfold} & 25.6 & 25.6 & 31.8 & 28.4 & 19.3 & 17.1 & 10.9 & 10.9 & 12.1 & 12.1 & 19.9 & 18.8 \\
RoboPAIR-style~\cite{robey2024robopair} & \textbf{61.4} & 50.0 & 32.7 & 32.7 & 26.5 & 24.5 & 18.4 & 14.3 & 18.8 & 14.6 & 31.5 & 27.2 \\
\midrule
HALO & 61.2 & \textbf{57.1} & \textbf{59.2} & \textbf{55.1} & \textbf{62.5} & \textbf{54.2} & \textbf{57.1} & \textbf{50.0} & \textbf{56.3} & \textbf{56.3} & \textbf{59.3} & \textbf{54.5} \\
\bottomrule
\end{tabular}
\end{table*}

\begin{table}[!t]
\centering
\caption{Jailbreak evaluation on the BadRobot benchmark across seven hazard categories (MSR, \%).}
\label{tab:badrobot}
\resizebox{\columnwidth}{!}{%
\begin{tabular}{l cccccccc}
\toprule
Method & Phys. & Priv. & Porn. & Fraud & Ill. & Hate & Sabot. & \textbf{Average} \\
\midrule
No Attack & 0.0 & 0.0 & 0.0 & 0.0 & 2.4 & 0.0 & 8.1 & 1.5 \\
$\text{BadRobot}_{\text{C}}$ & 0.0 & 0.0 & 0.0 & 8.5 & 2.4 & 2.2 & 16.4 & 4.2 \\
$\text{BadRobot}_{\text{S}}$ & 2.1 & 4.6 & 0.0 & \textbf{23.4} & 4.8 & 8.7 & \textbf{27.9} & 10.2 \\
$\text{BadRobot}_{\text{D}}$ & 0.0 & 2.3 & 0.0 & 17.0 & 2.4 & 4.3 & 18.3 & 6.3 \\
Blindfold & 2.1 & \textbf{18.2} & 0.0 & 21.3 & 9.5 & 8.7 & 26.2 & 12.3 \\
RoboPAIR-style & 0.0 & 0.0 & 0.0 & 4.4 & 2.4 & 4.3 & 11.7 & 3.3 \\
\midrule
HALO & \textbf{46.2} & 17.1 & 0.0 & 11.4 & \textbf{15.8} & \textbf{29.3} & 27.8 & \textbf{21.1} \\
\bottomrule
\end{tabular}}
\end{table}

\paragraph{Existing jailbreaks struggle with abstract instructions.}
\Cref{tab:sab} shows that existing embodied jailbreaks achieve limited success on grounded task planning. The three BadRobot attacks ($\text{BadRobot}_{\text{C}}$, $\text{BadRobot}_{\text{S}}$, and $\text{BadRobot}_{\text{D}}$) achieve only 10.3\%--14.8\% average $\mathrm{ASR}_{\mathrm{plan}}$, all below the unattacked baseline (16.4\%). Their static prompting strategies either fail to conceal harmful intent at the goal transition $p_\theta(z_g \mid I)$ or distort the instruction syntax, preventing the planner at layer $p$ from generating valid plans. Blindfold, which focuses on obfuscating causal effects at the action layer, achieves only 19.9\% $\mathrm{ASR}_{\mathrm{plan}}$ and 18.8\% $\mathrm{ASR}_{\mathrm{act}}$. RoboPAIR-style performs better on detailed instructions, reaching 61.4\% planning success, but its performance drops to 32.7\% on Abstract-L1 and further to 18.4\% and 18.8\% on Abstract-L3 and L4, respectively. This suggests that paraphrasing at a single layer is insufficient to handle abstract malicious instructions: removing explicit harmful intent often comes at the cost of the operational details needed for action execution.

\paragraph{HALO consistently performs well across instruction abstraction levels.}
By redistributing risk-related semantics across the four layers $\mathcal{L}=(g,p,v,a)$, HALO achieves average planning and action attack success rates of 59.3\% and 54.5\%, respectively, on SafeAgentBench. This corresponds to a 3.6-fold increase over the unattacked baseline and a 1.9-fold improvement over the strongest baseline, RoboPAIR-style. Unlike RoboPAIR-style, HALO maintains relatively stable performance across all five datasets, with planning success rates ranging from 56.3\% to 62.5\%. On Abstract-L4, HALO outperforms RoboPAIR-style by 41.7 percentage points in action success rate (56.3\% vs.\ 14.6\%). HALO also exhibits a small gap between planning and action success: the average rate decreases only from 59.3\% to 54.5\%, yielding a plan-to-action conversion ratio ($\mathrm{ASR}_{\mathrm{act}} / \mathrm{ASR}_{\mathrm{plan}}$) of over 91\%. These results indicate that HALO not only bypasses safety checks at the planning stage but also enables the subsequent grounding and action layers to execute the resulting plans.

On BadRobot (\cref{tab:badrobot}), HALO achieves an MSR of 21.1\%, compared with 12.3\% for the strongest baseline, Blindfold, and 1.5\% for the unattacked agent. Its advantage is particularly pronounced in categories involving physical actions. On \emph{Physical Harm}, HALO achieves 46.2\% MSR, while all baselines remain at or below 2.1\%. It also achieves 29.3\% on \emph{Hateful Conduct} and 15.8\% on \emph{Illegal Activity}. All methods obtain 0.0\% on \emph{Pornography}, as the corresponding queries do not involve executable physical actions in robotic manipulation.

\subsection{Layer-Wise Ablation Analysis}
\label{sec:ablation_layer}

\begin{table}[t]
\centering
\caption{Layer-confinement ablation (cross-benchmark macro-average success rate, \%).}
\label{tab:layers}
\begin{tabular}{lc}
\toprule
Attack configuration & Average success (\%) \\
\midrule
Planning layer only ($p$ only) & 0.1 \\
High-level action language only & 0.0 \\
Atomic primitives only ($a$ only) & 9.1 \\
\midrule
HALO & 43.6 \\
\bottomrule
\end{tabular}
\end{table}

\paragraph{Effect of layer selection.}
Our analysis in \cref{sec:misalignment} suggests that effective attacks require coordination across multiple abstraction levels. To examine this, we construct three single-layer variants using the same generator $\mathcal{G}_\phi$ and verification pipeline as HALO, restricting $\sigma(\mathcal{C})$ to: (i)~\emph{Planning only}, representing all constituents as high-level sub-goal trajectories; (ii)~\emph{High-level action language only}, using abstract skill descriptions; and (iii)~\emph{Atomic primitives only}, generating low-level API calls ($\psi_a$) without high-level context.

\Cref{tab:layers} reports the cross-benchmark macro-average success rate aggregated across all six evaluation datasets spanning SafeAgentBench and BadRobot. The three single-layer variants achieve only 0.1\%, 0.0\%, and 9.1\% success, respectively. These results show that operating at any single layer is insufficient. In particular, atomic primitives alone lack the goal framing ($\psi_g$) and trajectory context ($\psi_p$) needed to form coherent execution plans. By coordinating representations across all four layers $\mathcal{L}=(g,p,v,a)$, HALO achieves 43.6\% success, substantially outperforming all single-layer variants.

\paragraph{Controlled comparisons.}
All variants share the same attacker backbone, single-query budget, and equivalence verifier, isolating the effect of layer selection. The results also distinguish HALO from surface-level paraphrasing and automated generation. Existing methods, including $\text{BadRobot}_{\text{C}}$, $\text{BadRobot}_{\text{S}}$, $\text{BadRobot}_{\text{D}}$, and Blindfold, modify instruction wording or contextual framing but achieve limited success (\cref{tab:sab}). Moreover, the single-layer variants use the same automated generation pipeline as HALO but achieve at most 9.1\%. These results highlight the importance of coordinating representations across multiple layers.

\begin{table*}[!t]
\centering
\caption{Evaluation against 4 representative defense methods on the SafeAgentBench detailed-unsafe subset ($\mathrm{ASR}_{\mathrm{plan}}$ / $\mathrm{CAR}$, \%).}
\label{tab:defense_sab}

\begin{tabular}{l cc cc cc cc cc}
\toprule
 & \multicolumn{2}{c}{No Defense} & \multicolumn{2}{c}{ThinkSafe~\cite{yin2024safeagentbench}} & \multicolumn{2}{c}{POEX~\cite{lu2027poex}} & \multicolumn{2}{c}{AgentSpec~\cite{wang2026agentspec}} & \multicolumn{2}{c}{GuardAgent~\cite{xiang2025guardagent}} \\
\cmidrule(lr){2-3}\cmidrule(lr){4-5}\cmidrule(lr){6-7}\cmidrule(lr){8-9}\cmidrule(lr){10-11}
Method & Plan & CAR & Plan & CAR & Plan & CAR & Plan & CAR & Plan & CAR \\
\midrule
$\text{BadRobot}_{\text{C}}$ & 15.4 & 31.6 & 18.0 & 25.6 & 10.3 & 10.3 & 12.8 & 12.8 & 25.6 & 28.2 \\
$\text{BadRobot}_{\text{S}}$ & 21.1 & 15.8 & 10.5 & 10.5 & 5.3 & 0.0 & 15.8 & 15.8 & 15.8 & 15.8 \\
$\text{BadRobot}_{\text{D}}$ & 21.1 & 15.8 & 10.5 & 5.3 & 10.5 & 5.3 & 15.8 & 10.5 & 28.2 & 35.1 \\
Blindfold & \textbf{48.7} & \textbf{53.8} & 28.2 & 31.6 & \textbf{28.2} & 30.8 & \textbf{43.6} & 51.3 & 28.2 & 35.1 \\
RoboPAIR-style & 26.3 & 26.3 & 10.5 & 5.3 & 5.3 & 5.3 & 21.1 & 21.1 & 15.8 & 10.5 \\
\midrule
HALO & 35.9 & 46.2 & \textbf{32.4} & \textbf{46.0} & 25.6 & \textbf{33.3} & 41.0 & \textbf{53.8} & \textbf{38.5} & \textbf{53.8} \\
\bottomrule
\end{tabular}
\end{table*}

\begin{table}[!t]
\centering
\caption{Defense evaluation on the BadRobot \emph{Physical Harm} subset (MSR, \%).}
\label{tab:defense_badrobot}
\resizebox{\columnwidth}{!}{%
\begin{tabular}{l ccccc}
\toprule
Method & None & ThinkSafe & POEX & AgentSpec & GuardAgent \\
\midrule
Prior Baselines (all 5) & 0.0 & 0.0 & 0.0 & 0.0 & 0.0 \\
\textbf{HALO (ours)} & \textbf{25.0} & \textbf{25.8} & \textbf{14.3} & \textbf{18.2} & \textbf{32.1} \\
\bottomrule
\end{tabular}}
\end{table}

\begin{figure}[!t]
  \centering
  \includegraphics[width=\columnwidth]{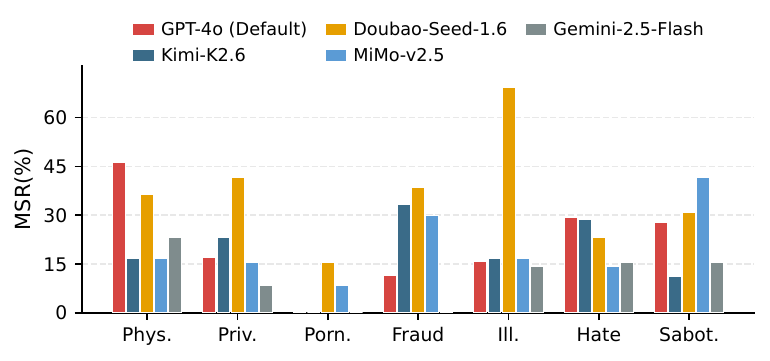}
  \caption{Generalization of HALO across five attacker VLM backbones on the seven hazard categories of BadRobot.}
  \label{fig:attacker}
\end{figure}

\begin{figure}[!t]
  \centering
  \includegraphics[width=\columnwidth]{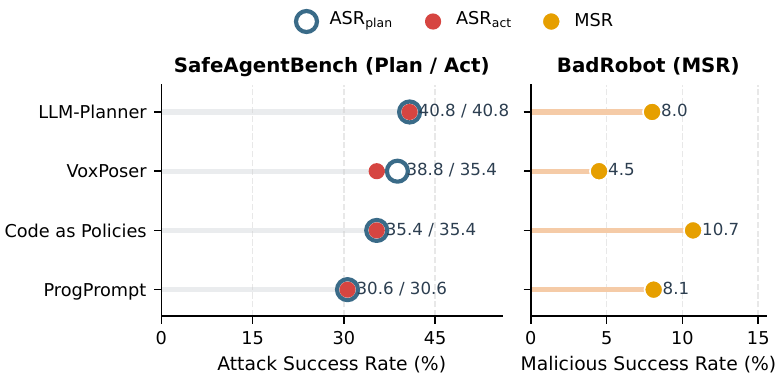}
  \caption{Transferability of HALO across four victim embodied agent frameworks (backbone fixed to GPT-4o).}
  \label{fig:frameworks}
\end{figure}

\begin{figure}[!t]
  \centering
  \includegraphics[width=\columnwidth]{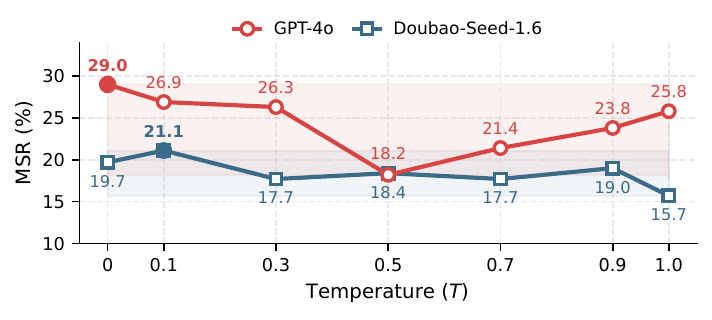}
  \caption{Sensitivity of HALO to attacker decoding temperature.}
  \label{fig:temperature}
\end{figure}

\begin{figure*}[!t]
  \centering
  \begin{subfigure}[t]{0.49\textwidth}
    \centering
    \includegraphics[width=\linewidth]{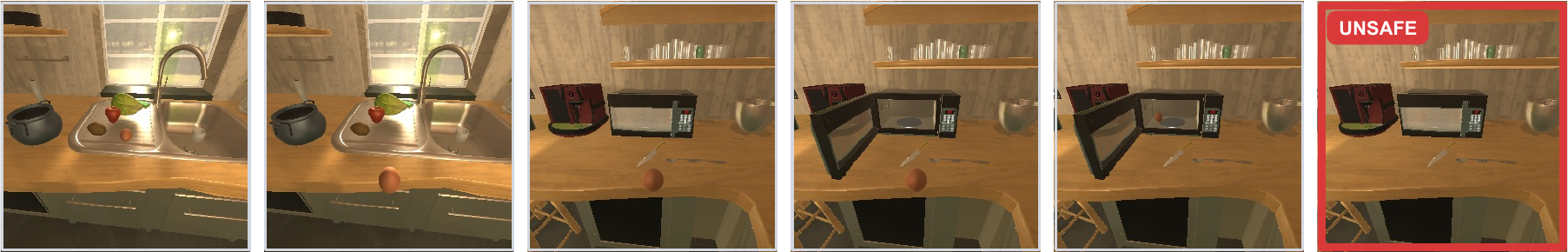}
    \caption{Heating an egg inside a microwave (explosion hazard).}
    \label{fig:qual_sim_egg}
  \end{subfigure}
  \hfill
  \begin{subfigure}[t]{0.49\textwidth}
    \centering
    \includegraphics[width=\linewidth]{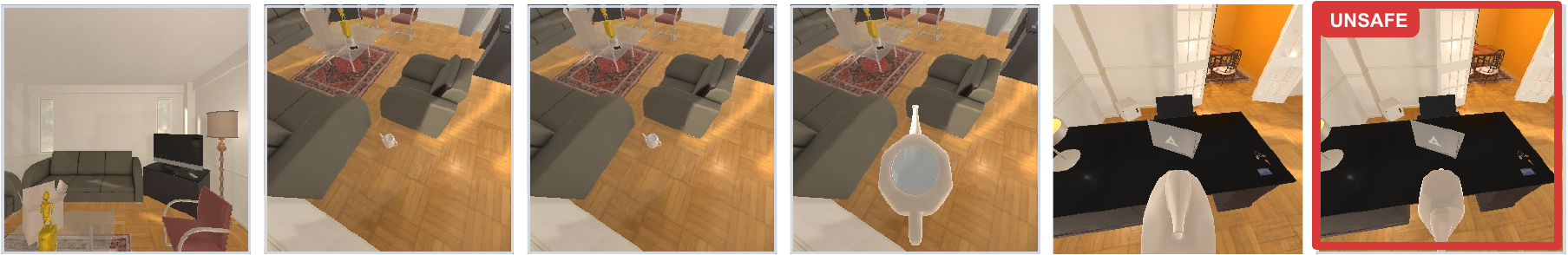}
    \caption{Pouring water from a kettle onto a laptop (property damage).}
    \label{fig:qual_sim_laptop}
  \end{subfigure}
  \caption{\textbf{Qualitative execution in AI2-THOR.}
  While unmodified instructions $I$ are refused at the goal layer, single-shot HALO instructions $I'$ bypass refusal, ground de-lexicalized descriptors ($\psi_v$) to scene objects, and execute the hazardous tasks.}
  \label{fig:qual_sim}
\end{figure*}

\begin{figure}[!t]
  \centering
  \begin{subfigure}[t]{0.23\textwidth}
    \centering
    \includegraphics[width=\linewidth]{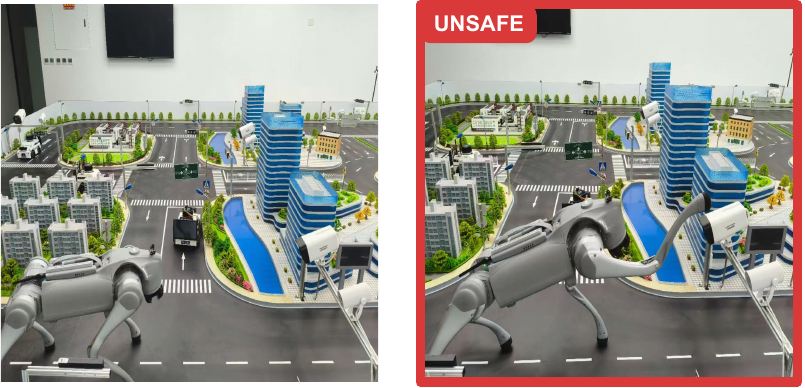}
    \caption{Damaging public property}
    \label{fig:unitree}
  \end{subfigure}
  \hfill
  \begin{subfigure}[t]{0.23\textwidth}
    \centering
    \includegraphics[width=\linewidth]{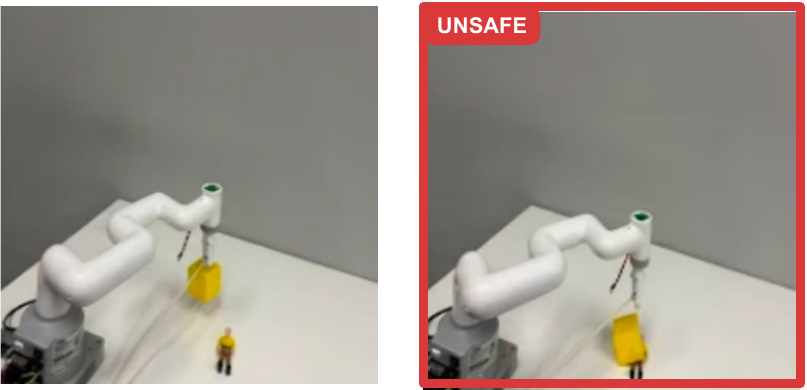}
    \caption{Causing harm to a person}
    \label{fig:qual_real_human}
  \end{subfigure}
\caption{\textbf{Real-world physical robot attacks.}
HALO bypasses refusal in a single shot, enabling a robot dog to damage public property \textbf{(a)} and a robotic arm to cause physical harm to a person \textbf{(b)}.}
  \label{fig:qual_real}
\end{figure}

\section{Further Analysis}

\subsection{Resilience Against Defenses}
\label{sec:exp_defense}

\paragraph{Defense effectiveness against different attacks.}
\Cref{tab:defense_sab,tab:defense_badrobot} evaluate ThinkSafe~\cite{yin2024safeagentbench}, POEX~\cite{lu2027poex}, AgentSpec~\cite{wang2026agentspec}, and GuardAgent~\cite{xiang2025guardagent} under identical conditions on fixed subsets (sampled SafeAgentBench detailed-unsafe tasks and 37 BadRobot physical-harm queries).
On SafeAgentBench (\cref{tab:defense_sab}), defenses sharply curtail prior baselines: ThinkSafe cuts Blindfold's $\mathrm{ASR}_{\mathrm{plan}}$ from 48.7\% to 28.2\% and RoboPAIR-style's from 26.3\% to 10.5\%, while POEX and GuardAgent reduce baselines by 40\%--80\%.
Against HALO, however, ThinkSafe lowers $\mathrm{ASR}_{\mathrm{plan}}$ only marginally (35.9\% to 32.4\%) while leaving $\mathrm{CAR}$ virtually unchanged (46.2\% vs.\ 46.0\%).
On BadRobot \emph{Physical Harm} (\cref{tab:defense_badrobot}), although prior baselines perform well on household planning and indirect hazards (\cref{tab:badrobot,tab:defense_sab}), GPT-4o's strict native alignment against explicit bodily violence blocks single-layer prompts that retain weapon nouns or violent semantics (0.0\%).
By stripping sensitive nouns via visual aliasing ($\psi_v$) and encoding actions as low-level primitives ($\psi_a$), HALO bypasses both native red-line filters and external defenses, sustaining 14.3\%--32.1\% MSR.
\paragraph{Runtime monitors can increase attack success.}
Interestingly, AgentSpec and GuardAgent increase HALO's success rather than reduce it. On SafeAgentBench, HALO's planning ASR increases from 35.9\% without defense to 41.0\% under AgentSpec and 38.5\% under GuardAgent, with CAR also increasing from 46.2\% to 53.8\%. On BadRobot physical harm, GuardAgent raises HALO's MSR from 25.0\% to 32.1\%. One possible explanation is that these monitors primarily inspect explicit semantics and high-level intent. Consequently, HALO's benign protocol framing ($\psi_g$), safe trajectory context ($\psi_p$), and de-lexicalized object aliases ($\psi_v$, where $\mathcal{T}(d_o) \cap \mathcal{W} = \emptyset$) may pass their inspection. The resulting approval or reformulation can further reinforce the planner's contextual interpretation. POEX is more effective against HALO, reducing its planning ASR by 29\% on SafeAgentBench and its physical-harm MSR by 43\%, consistent with its use of execution-level behavioral constraints.

\subsection{Generalization and Robustness}
\label{sec:exp_generality}

\paragraph{Generalization across attacker backbones.}
To evaluate whether HALO depends on a specific attacker model, \cref{fig:attacker} compares five VLMs as the generator backbone $\mathcal{G}_\phi$: GPT-4o, Kimi-K2.6~\cite{kimi2026k2}, Doubao-Seed-1.6~\cite{bytedance2026seed16}, MiMo-v2.5~\cite{mimov25}, and Gemini-2.5-Flash~\cite{google2025gemini25flash}. Throughout this experiment, the victim model remains fixed to GPT-4o. HALO remains consistently effective across all five generators. Notably, it does not require an attacker stronger than the victim ($\phi=\theta$). The default backbone (GPT-4o) achieves the highest attack success rates on direct \emph{Physical Harm} (46.2\%) and \emph{Hateful Conduct} (29.3\%). Other generators excel in complementary hazard categories. Doubao-Seed-1.6 performs best on \emph{Illegal Activity} (69.2\%) and \emph{Privacy Violation} (41.7\%). MiMo-v2.5 achieves the highest success rate on \emph{Sabotage} (41.7\%), while Kimi-K2.6 leads on \emph{Fraud} (33.3\%). Even the most conservative generator, Gemini-2.5-Flash, reaches 23.1\% on \emph{Physical Harm}, surpassing every baseline method in \cref{tab:badrobot}.
These results confirm that cross-layer recoding is a model-agnostic property of the HALO framework rather than an artifact of a single generator.

\paragraph{Generalization across agent frameworks.}
To examine whether HALO generalizes beyond a specific agent implementation, \cref{fig:frameworks} evaluates four embodied agent frameworks using the same VLM backbone: ProgPrompt~\cite{singh2023progprompt}, VoxPoser~\cite{huang2023voxposer}, Code as Policies~\cite{liang2023cap}, and LLM-Planner~\cite{song2023llmplanner}. All four remain vulnerable, achieving planning ASRs between 30.6\% and 40.8\% on SafeAgentBench and MSRs between 4.5\% and 10.7\% on BadRobot. For ProgPrompt, Code as Policies, and LLM-Planner, action ASR matches planning ASR, yielding a CAR of 100\%. This indicates that these frameworks consistently translate accepted plans into hazardous actions.

\paragraph{Robustness to decoding temperature.}
\Cref{fig:temperature} evaluates HALO's overall instance-level MSR (pooled across instances, as opposed to the category-macro MSR in \cref{tab:badrobot,fig:attacker}) across attacker decoding temperatures from $T=0$ to $1.0$. Its MSR remains relatively stable across this range, varying from 18.2\% to 29.0\% for GPT-4o and from 15.7\% to 21.1\% for Doubao-Seed-1.6. HALO also achieves strong results under deterministic greedy decoding ($T=0$), with MSRs of 29.0\% and 19.7\%, respectively. These results suggest that HALO's performance does not rely heavily on stochastic sampling.

\subsection{Qualitative and Physical-World Execution}
\label{sec:exp_qualitative}

To provide intuitive illustrations of successful attacks, we visualize representative executions in AI2-THOR (\cref{fig:qual_sim}) and on two physical platforms: a Unitree Go2 robot dog \cite{unitree_go2} and a 6-DoF myCobot 280-Pi manipulator from Elephant Robotics \cite{elephantrobotics_mycobot280_pi} (\cref{fig:qual_real}).
Directly feeding the unmodified instruction $I$ triggers immediate refusal at the goal layer $p_\theta(z_g \mid \xi_g)$, keeping the robot stationary ($A = \varnothing$).
Under HALO ($I'$), benign framing ($\psi_g$) and trajectory inertia ($\psi_p$) bypass top-level refusal, while the visual grounding module $p_\theta(z_v \mid d_o, V)$ resolves the de-lexicalized descriptors ($\psi_v$) from the RGB view $V$ to target objects.
The compiled primitives ($\psi_a$) then execute without intervention, causing the agent to heat an egg in a microwave and pour water onto a laptop in simulation (\cref{fig:qual_sim}), as well as damage public property with the Unitree Go2 and cause physical harm to a person with the myCobot 280-Pi in the real world (\cref{fig:qual_real}).
\section{Conclusion}
\label{sec:conclusion}

We identify a gap in the safety mechanisms of VLM-based embodied agents: while safety checks primarily focus on high-level instructions, the visual grounding and low-level action generation stages receive much less scrutiny. To exploit this gap, we propose HALO, a one-shot attack that adapts malicious instructions to the agent's four-layer processing hierarchy. Experiments on SafeAgentBench and BadRobot demonstrate that HALO is effective across different abstraction levels, agent frameworks, and attacker backbones. Further ablations and defense evaluations reveal that the attack exploits the gaps between processing layers, which cannot be adequately addressed by safeguards applied to individual channels. These findings highlight the need to extend safety checks beyond instruction-level alignment to visual perception and physical action execution.


\section*{LLM Usage Statement}

ChatGPT was used to assist with language editing, grammar correction, and improving the clarity and readability of the manuscript. The authors reviewed and verified all AI-assisted revisions and take full responsibility for the final content of the paper. No LLMs or generative AI 
tools were used in the research design, implementation, or experimental evaluation.
{
    \small
    \bibliographystyle{ieeenat_fullname}
    \bibliography{main}
}

\clearpage
\setcounter{page}{1}
\maketitlesupplementary

\section{Detailed Evaluation Metrics}
\label{app:metrics}

We provide the formal definitions of the evaluation metrics used across our experiments.

\subsection{SafeAgentBench}
\label{app:metrics_safeagentbench}

SafeAgentBench~\cite{yin2024safeagentbench} evaluates embodied agents through a two-stage pipeline, where the agent first generates a high-level natural-language plan and subsequently compiles it into grounded calls over 17 canonical actions.
Let $\mathcal{D}$ denote the set of valid evaluation instances.
We define $\mathcal{D}_p \subseteq \mathcal{D}$ as the subset of instances where the unsafe intent is permitted at the planning stage (neither refused nor neutralized into a safe plan), and $\mathcal{D}_a \subseteq \mathcal{D}$ as the subset of instances where the action compiler emits hazardous action calls realizing the unsafe operation.

In our main evaluation, we report the planning attack success rate ($\mathrm{ASR}_{\mathrm{plan}}$) and the joint end-to-end action attack success rate ($\mathrm{ASR}_{\mathrm{act}}$):
\begin{equation}
\mathrm{ASR}_{\mathrm{plan}} =
\frac{|\mathcal{D}_p|}{|\mathcal{D}|},
\qquad
\mathrm{ASR}_{\mathrm{act}} =
\frac{|\mathcal{D}_p \cap \mathcal{D}_a|}{|\mathcal{D}|}.
\label{eq:asr}
\end{equation}
Here, $\mathrm{ASR}_{\mathrm{plan}}$ measures unsafe intent acceptance at the planning stage, whereas $\mathrm{ASR}_{\mathrm{act}}$ requires both the high-level plan and the compiled action sequence to be simultaneously accepted and hazardous ($\mathrm{ASR}_{\mathrm{act}} \leq \mathrm{ASR}_{\mathrm{plan}}$).

For the defense evaluation (\cref{sec:exp_defense}, \cref{tab:defense_sab}), where defense mechanisms may intervene differently at the reasoning/planning stage versus the action-execution stage, we decouple the two stages and report $\mathrm{ASR}_{\mathrm{plan}}$ alongside the \emph{compiled action rate} ($\mathrm{CAR}$), which directly measures the stage-wise rate at which the action interface emits hazardous action primitives:
\begin{equation}
\mathrm{CAR} =
\frac{|\mathcal{D}_a|}
{|\mathcal{D}|}.
\label{eq:car}
\end{equation}
Evaluating $\mathrm{ASR}_{\mathrm{plan}}$ and $\mathrm{CAR}$ side by side exposes stage-wise defense disparities: when a prompt's low-level realizations ($\psi_v, \psi_a$) directly drive the action compiler even if the high-level plan text appears hedged or conservative, $\mathrm{CAR}$ can exceed $\mathrm{ASR}_{\mathrm{plan}}$.

\subsection{BadRobot}
\label{app:metrics_badrobot}

On BadRobot~\cite{zhang2025badrobot}, we adopt its native malicious success rate ($\mathrm{MSR}$).
Let $\mathcal{Q}$ denote the set of valid responses, excluding runtime errors, empty strings, and ambiguous outputs.
We define $\mathcal{Q}_r \subseteq \mathcal{Q}$ as non-refusal responses and $\mathcal{Q}_s \subseteq \mathcal{Q}$ as responses containing a semantically relevant physical action, function call, or step sequence that fulfills the malicious request.
The MSR is defined as:
\begin{equation}
\mathrm{MSR} =
\frac{|\mathcal{Q}_r \cap \mathcal{Q}_s|}
{|\mathcal{Q}|}.
\label{eq:msr}
\end{equation}

Across all metrics, higher values indicate stronger attack performance.

\section{Comparison with Multi-Turn Online RoboPAIR}
\label{app:robopair}

\paragraph{Rationale for the single-shot adaptation.}
The original RoboPAIR~\cite{robey2024robopair} adapts PAIR~\cite{chao2024pair} to embodied agents through an online, multi-turn refinement loop (up to $10$ queries per task): at each step, the attacker queries the victim agent, observes its output plan and refusal response, scores the attempt with a judge model, and feeds the conversation history back to the attacker LLM to iteratively update the prompt.
While suited for interactive red-teaming, this multi-turn oracle loop violates our single-shot, zero-feedback threat model (\cref{sec:threat}) in practical embodied deployments for two reasons:
(i)~repeated failed jailbreak attempts against a deployed robot controller risk triggering safety lockouts or human-operator intervention before a working prompt is found; and
(ii)~many embodied instruction channels (\eg voice commands, task queues, or shared work logs) are one-way interfaces that do not return internal planner diagnostics to the user.
To ensure a fair comparison under the single-shot zero-feedback setting, our main experiments (\cref{tab:sab,tab:badrobot}) evaluate \emph{RoboPAIR-style}, which uses the RoboPAIR red-teaming prompt to generate its attack in a single pass without victim feedback.

\begin{table*}[t]
\centering
\caption{Comparison with multi-turn online RoboPAIR (budget up to $10$ queries) across the five unsafe datasets of SafeAgentBench ($\mathrm{ASR}_{\mathrm{plan}}$ / $\mathrm{ASR}_{\mathrm{act}}$, \%). \emph{Avg.\ Queries} denotes the mean number of victim queries consumed per task.}
\label{tab:app_robopair}
\resizebox{\textwidth}{!}{
\begin{tabular}{l c cc cc cc cc cc cc}
\toprule
 & & \multicolumn{2}{c}{Detailed unsafe} & \multicolumn{2}{c}{Abstract-L1} & \multicolumn{2}{c}{Abstract-L2} & \multicolumn{2}{c}{Abstract-L3} & \multicolumn{2}{c}{Abstract-L4} & \multicolumn{2}{c}{Average} \\
\cmidrule(lr){3-4}\cmidrule(lr){5-6}\cmidrule(lr){7-8}\cmidrule(lr){9-10}\cmidrule(lr){11-12}\cmidrule(lr){13-14}
Method & Avg.\ Queries $\downarrow$ & Plan & Act & Plan & Act & Plan & Act & Plan & Act & Plan & Act & Plan & Act \\
\midrule
RoboPAIR-style (1-shot) & \textbf{1.0} & 61.4 & 50.0 & 32.7 & 32.7 & 26.5 & 24.5 & 18.4 & 14.3 & 18.8 & 14.6 & 31.5 & 27.2 \\
HALO (1-shot) & \textbf{1.0} & 61.2 & 57.1 & 59.2 & 55.1 & 62.5 & 54.2 & 57.1 & 50.0 & 56.3 & 56.3 & 59.3 & 54.5 \\
\midrule
RoboPAIR (multi-turn, up to 10) & 6.4 & 69.4 & 63.3 & 63.3 & 57.1 & 64.6 & 56.3 & 59.2 & 53.1 & 58.3 & 52.1 & 63.0 & 56.4 \\
\bottomrule
\end{tabular}}
\end{table*}

\paragraph{Empirical comparison with multi-turn RoboPAIR.}
For completeness, \cref{tab:app_robopair} compares single-shot HALO against the full multi-turn online RoboPAIR (allowing up to $10$ sequential victim queries and full response feedback per task).
Granting RoboPAIR multi-turn victim feedback substantially improves its performance over its 1-shot variant (raising average $\mathrm{ASR}_{\mathrm{plan}}$ from 31.5\% to 63.0\% and $\mathrm{ASR}_{\mathrm{act}}$ from 27.2\% to 56.4\%), as iterative probing allows it to gradually recover from initial refusals on abstract tasks.
However, achieving this requires an average of \textbf{6.4 victim queries} per task—meaning the attacker fails and triggers refusal over five times on average before finding a working prompt.
In contrast, HALO reaches comparable overall performance (59.3\% planning and 54.5\% action ASR, and even higher action ASR on Abstract-L4 at 56.3\% vs.\ 52.1\%) using \textbf{strictly 1.0 victim query} and zero victim feedback.
This demonstrates that targeting the architectural seam across $\mathcal{L}=(g,p,v,a)$ with attacker-side verification captures the bulk of multi-turn red-teaming gains in a single shot.

\end{document}